\PassOptionsToPackage{hidelinks}{hyperref}

\documentclass[a4paper,USenglish,nolineno]{socg-lipics-v2021}

\usepackage{amsmath,amssymb,mathtools}
\usepackage{todonotes}
\usepackage[hidelinks]{hyperref}
\usepackage{xcolor}
\hypersetup{
    colorlinks=true,
    linkcolor=blue,
    urlcolor=blue,
    citecolor=blue
}
\usepackage{thmtools}

\title{(Almost-)Optimal Centerpoints in Deterministic Polynomial Time}
\titlerunning{(Almost-)Optimal Centerpoints in Deterministic Polynomial Time}

\author{Sandip Das}
{Indian Statistical Institute, Kolkata, India}
{sandip.das69@gmail.com}
{0000-0001-7565-8593}
{}

\author{Sk Samim Islam}
{University of Electronic Science and Technology of China, Chengdu, China}
{samimislam08@gmail.com}
{0009-0007-8974-5920}
{}

\author{Ritam Manna Mitra}
{Indian Statistical Institute, Kolkata, India}
{rmmitra98@gmail.com}
{}
{}

\authorrunning{S. Das, S. S. Islam, and R. M. Mitra}
\Copyright{Sandip Das, Sk Samim Islam, and Ritam Manna Mitra}

\ccsdesc[500]{Theory of computation~Computational geometry}
\ccsdesc[300]{Theory of computation~Approximation algorithms analysis}
\keywords{Centerpoints, Tukey depth, deterministic algorithms, high dimensions}
\hideLIPIcs
\DeclareMathOperator{\aff}{aff}
\DeclareMathOperator{\conv}{conv}
\DeclareMathOperator{\rank}{rank}
\DeclareMathOperator{\diag}{diag}
\DeclareMathOperator{\depth}{depth}
\newcommand{\R}{\mathbb{R}}
\newcommand{\Q}{\mathbb{Q}}
\newcommand{\trans}{^{\mathsf T}}
\newcommand{\norm}[1]{\lVert #1\rVert_2}

\renewenvironment{claimproof}[1][\proofname]
  {\begin{proof}[#1]}
  {\end{proof}}

\begin{document}
\maketitle

\begin{abstract}
The centerpoint theorem states that for every multiset of $n$
points in $\mathbb{R}^d$, there exists a point $q$ such that
every closed halfspace containing $q$ contains at least
$\lceil n/(d+1)\rceil$ points of the multiset.
The depth of a point is the minimum number of input points
contained in any closed halfspace containing it.
When $d$ is part of the input, whether a point of depth
$\Omega(n/d)$ can be computed in time polynomial in both
$n$ and $d$ has been an open question in the
literature.

For $d=2$, Jadhav and Mukhopadhyay gave a deterministic
linear-time algorithm for computing a centerpoint of depth
at least $\lceil n/3\rceil$.
Clarkson, Eppstein, Miller, Sturtivant, and Teng obtained
a randomized polynomial-time algorithm for computing a
point of depth $\Omega(n/d^2)$.
Subsequently, Har-Peled and Jones improved the running time
while retaining a depth guarantee of $\Omega(n/d^2)$
and explicitly asked whether a point of depth $\Omega(n/d)$
can be computed in polynomial time.
Cherapanamjeri gave a randomized polynomial-time algorithm
for computing spatially approximate centerpoints with
a depth guarantee of $\Omega(n/d)$, in a different setup.
More recently, Dutta and Pisula obtained a randomized
polynomial-time algorithm for computing a point of
depth $\Omega(n/(d\log^2 d))$.

In this paper, we solve the  open question
by showing that a point of depth $\Omega(n/d)$
can be computed in deterministic polynomial time in both
$n$ and $d$.

\end{abstract}

\section{Introduction}\label{sec:intro}
Let $P=(p_1,\ldots,p_n)$ be a nonempty indexed multiset of points in
$\R^d$, where $d\geq 1$. Equal points at different indices are counted
with their multiplicities. The \emph{Tukey depth} (or \textit{depth}) of a point
$q\in\R^d$ is
$$
\depth_P(q)=\min\bigl\{|\{i\in\{1,\ldots,n\}:p_i\in H\}|:
H\text{ is a closed halfspace containing }q\bigr\}.
$$
For $\alpha>0$, a point of depth at least $\alpha n$ is an
$\alpha$-centerpoint. A \emph{centerpoint} of $P$ is a point of depth
at least $\lceil n/(d+1)\rceil$. We write $\conv(P)$ for the convex
hull of the input points, namely the set of their convex combinations.
The affine hull $\aff(P)$ is the smallest affine subspace containing
them, and $s=\dim\aff(P)$ is its dimension.

The centerpoint theorem, established by Rado~\cite{Rado46}
in 1946, states that every nonempty finite point multiset
in $\R^d$ has a centerpoint in its convex hull. Applied within the affine hull of $P$, it gives a point
of depth at least $\lceil n/(s+1)\rceil$. This existence theorem
follows from Helly's theorem, but does not itself give an algorithm
whose running time is polynomial when the dimension is part of the
input.

For planar point sets, Jadhav and Mukhopadhyay~\cite{JM93,JM94}
gave a deterministic $O(n)$-time algorithm for computing a point of
depth at least $\lceil n/3\rceil$, attaining the full centerpoint
guarantee in the plane.

Clarkson, Eppstein, Miller, Sturtivant, and Teng~\cite{CEMST93,CEMST96}
gave randomized polynomial-time algorithms for computing a point of
depth $\Omega(n/d^2)$ using repeated Radon-point computation.
Har-Peled and Jones~\cite{HPJ19,HPJ21} improved the running time
from $\widetilde O(d^9)$ to $\widetilde O(d^7)$ in the sampling
model, while retaining the same depth guarantee, where $\widetilde O$
suppresses polylogarithmic factors. They explicitly asked whether a
point of depth $\Omega(n/d)$ can be computed in polynomial
time~\cite{HPJ19}.
Miller and Sheehy~\cite{MS10} gave a deterministic algorithm for
computing a point of depth $\Omega(n/d^2)$ in $n^{O(\log d)}$ time
using Tverberg partitions.

Cherapanamjeri~\cite{Cherapanamjeri24} gave randomized
polynomial-time algorithms for computing spatially approximate
centerpoints with a depth fraction of order $1/d$. These guarantees
apply to Gaussian-smoothed distributions or spatially relaxed
halfspaces, rather than to the actual Tukey depth on the original
input points.
Dutta and Pisula~\cite{DP26} gave a randomized
polynomial-time algorithm for computing a point of depth
$\Omega(n/(d\log^2 d))$ for arbitrary point sets.
Very recently, in the extended version of their
paper~\cite{DP26full}, they improved the depth guarantee
to $\Omega(n/(d\log d\log\log d))$ using a randomized
algorithm running in weakly polynomial time. Har-Peled and Robson~\cite{HR24,HR26} also mentioned
that computing a $1/(d+1)$-centerpoint in time polynomial
in both $n$ and $d$ remains an open problem.

In this paper, we resolve the long-standing open question
of computing a point of depth $\Omega(n/d)$ in polynomial
time. Moreover, our algorithm is deterministic.

Diakonikolas, Tzamos, and Kane~\cite{DTK23} and
Jambulapati, Li, and Tian~\cite{JLT25} studied efficient
algorithms for approximate Forster transforms.
Dadush and Ramachandran~\cite{DR24} gave a deterministic
polynomial-time algorithm for frame scaling, which we
use to obtain our results.

The main observation of this paper is that the algorithm
of Dadush and Ramachandran~\cite{DR24}, originally developed
for matrix scaling, can be used to compute a point of depth
$\Omega(n/d)$. We establish a connection between the quantities
obtained from their algorithm and the Tukey depth of a suitably
weighted mean of a subset of the input points.
This connection allows us to resolve the problem in deterministic polynomial time.

\subsection{Our Contribution}\label{sec:contribution}
We first consider arbitrary real input. We work in the
\emph{real-RAM model}, commonly used in the literature, where addition, subtraction, multiplication,
division by a nonzero number, comparisons, and square roots of
nonnegative numbers are performed exactly and take constant time.
Polynomial time in this model means that the number of operations
is bounded by a polynomial in $n$ and $d$. This model does not
require finite binary encodings of the real input coordinates or
intermediate values.

Our first result establishes that a point of depth
$\Omega(n/d)$ can be computed in deterministic polynomial
time, even when the dimension is part of the input.
In fact, we obtain a stronger depth guarantee in terms
of the affine dimension of the input points.

\begin{theorem}\label{thm:main}
Let $P=(p_1,\ldots,p_n)$ be a nonempty indexed multiset of
points in $\R^d$, and let $s=\dim\aff(P)$.
There is a deterministic algorithm 
that runs in time polynomial in both $n$ and $d$ and
computes a point $q\in\conv(P)$ satisfying
\begin{equation}\label{eq:main}
\hfill
\depth_P(q)\geq\left\lceil\frac{n}{2(s+1)}\right\rceil
\geq\left\lceil\frac{n}{2(d+1)}\right\rceil
\hfill
\end{equation}
No rational-coordinate or general-position assumption is required.
\end{theorem}

To prove this result, we append a coordinate equal to one
to each input point and form a matrix whose columns are
the resulting vectors. We then select a row basis of this
matrix and apply the algorithm of Dadush and
Ramachandran~\cite{DR24} to it.
If their algorithm returns a subset violating a rank
inequality, we repeat the procedure on the points indexed
by this subset. We show that in each such iteration, the
rank decreases and the ratio of the number of remaining
points to the rank increases. Otherwise, their algorithm
returns a positive vector $z$. We use the square roots
of the entries of $z$ as weights and compute the weighted
mean of the remaining points. Using the bounds on
$\tau_i(z)$, defined in Section~\ref{sec:prelim}, we show
that every closed halfspace containing this mean contains
at least $\lceil n/(2(s+1))\rceil$ input points.

We next consider rational input in the ordinary bit model. The
total binary encoding length $L$ includes the numerators and
denominators of all coordinates and the integers $n$ and $d$.
The next theorem also requires the output point to be rational.

\begin{theorem}\label{thm:main2}
Let $P=(p_1,\ldots,p_n)$ be a nonempty indexed multiset of points in $\Q^d$, and let $s=\dim\aff(P)$. There is a deterministic polynomial-time algorithm over $L$, where $L$ is the total binary encoding length of the input, that computes a point $q\in\Q^d\cap\conv(P)$ satisfying
\begin{equation}\label{eq:main2}
\hfill
\depth_P(q)\geq\left\lceil\frac{n}{2(s+1)}\right\rceil
\geq\left\lceil\frac{n}{2(d+1)}\right\rceil
\hfill
\end{equation}
\end{theorem}
To prove this result, we use the rational-input version of
the algorithm of Dadush and Ramachandran~\cite{DR24}.
Instead of using the exact square roots of the entries of
$z$ as weights, we compute rational approximations to
these square roots. We show that these approximations
preserve the required depth guarantee. Computing these
weights and their weighted mean takes time polynomial
in $L$.

Both algorithms return a point in $\conv(P)$ and work
even when some input points coincide or lie in a
lower-dimensional affine subspace.

\subsection{Organization}
Section~\ref{sec:prelim} presents the preliminaries.
Section~\ref{sec:mainproof} proves Theorem~\ref{thm:main},
and Section~\ref{sec:rationalproof} proves
Theorem~\ref{thm:main2}.
Finally, Section~\ref{sec:conclusion} concludes the paper.

\section{Preliminaries}\label{sec:prelim}
\paragraph*{Notations.}
For a positive integer $m$, write $[m]=\{1,\ldots,m\}$.
All vectors, including the input points, are column vectors,
and $A\trans$ denotes the transpose of a matrix or vector $A$. A vector $x=(x_1,\ldots,x_m)\trans\in\R^m$
is called \emph{positive} if $x_i>0$ for every $i\in[m]$.
For $x=(x_1,\ldots,x_m)\trans$,
$\norm{x}=(\sum_{i=1}^m x_i^2)^{1/2}$ is its Euclidean norm.
The matrix $\diag(x)$ has diagonal entries $x_1,\ldots,x_m$ and
zero off-diagonal entries. A real symmetric matrix $A$ is
\emph{positive semidefinite} if $v\trans Av\geq 0$ for every
real vector $v$ of the appropriate dimension, and is
\emph{positive definite} if this inequality is strict whenever
$v\neq 0$. For real symmetric matrices of the same size,
$A\preceq B$ means that $B-A$ is positive semidefinite.

Throughout the paper, let $P=(p_1,\ldots,p_n)$ be a
nonempty indexed multiset of points in $\R^d$, where $d\geq 1$.
Equal points at different indices are counted with their
multiplicities.   For a nonempty index set $S\subseteq[n]$, let $P_S=(p_i)_{i\in S}$
be the corresponding submultiset, with indices in increasing order.
Vectors and matrix columns associated with $P_S$ use this same
order. If a matrix $W$ has columns indexed by $S$ and $T\subseteq S$,
then $W_T$ is the submatrix formed by the columns with indices in
$T$. For a matrix with $m$ consecutively indexed columns, the
column index set is $[m]$. We write $\rank(W)$ for the dimension
of its column space, equivalently its row space.

\paragraph*{Affine subspaces, affine functions, and halfspaces.}
An \emph{affine subspace} of $\R^d$ is a set of the form
$a+V=\{a+v:v\in V\}$, where $a\in\R^d$ and $V$ is a
linear subspace of $\R^d$. Its dimension is defined as
$\dim(V)$. The \emph{affine hull} of a nonempty point set
$P$, denoted by $\aff(P)$, is the smallest affine subspace
containing $P$. The \emph{affine dimension} of $P$ is
defined as $\dim\aff(P)$.

A function $f:\R^d\to\R$ is \emph{affine} if
$f(x)=g\trans x+b$ for some $g\in\R^d$ and $b\in\R$.
It preserves convex combinations: if
$x=\sum_{j=1}^k\lambda_j x_j$, where $\lambda_j\geq 0$ and
$\sum_{j=1}^k\lambda_j=1$, then
$f(x)=\sum_{j=1}^k\lambda_j f(x_j)$.
A closed halfspace has the form $\{x:f(x)\geq 0\}$ for a
nonconstant affine function $f$; its boundary is the hyperplane
$\{x:f(x)=0\}$. To lower-bound $\depth_P(q)$, it suffices to
consider halfspaces with boundary through $q$. Indeed, if
$f(q)\geq 0$, then $\{x:f(x)-f(q)\geq 0\}$ contains $q$ on
its boundary and is contained in $\{x:f(x)\geq 0\}$.

\paragraph*{Homogeneous coordinates.}

Let $U\in\R^{(d+1)\times n}$ be the matrix whose $i$-th
column is $u_i=(p_i\trans,1)\trans$, for $i\in[n]$.
For a nonempty $S\subseteq[n]$ with $m=|S|$, let
$U_S\in\R^{(d+1)\times m}$ be the submatrix of $U$
formed by the columns indexed by $S$. Its rank satisfies
$\rank(U_S)=1+\dim\aff(P_S)$. To see this, fix $j\in S$
and subtract column $u_j$ from every other column. The resulting
difference columns are $( (p_i-p_j)\trans,0)\trans$; their span
has dimension $\dim\aff(P_S)$. Column $u_j$ adds one independent
direction because its final coordinate is one.

Set $r=\rank(U_S)$, so $1\leq r\leq m$. A \emph{row basis}
$W\in\R^{r\times m}$ of $U_S$ consists of $r$ linearly
independent rows of $U_S$ spanning its row space. We include the
all-ones row (the last row of $U_S$) as the last row of $W$ and
select the remaining rows to complete a basis. Write $w_i$ for
the column of $W$ with index $i\in S$. Every $w_i$ is nonzero.

\begin{observation}\label{obs:rowbasis}
The row basis $W$ has the following properties:
\begin{enumerate}
\item For every affine function $f:\R^d\to\R$, there exists
$h\in\R^r$ such that $f(p_i)=h\trans w_i$ for every $i\in S$.
\item For every nonempty $T\subseteq S$,
$\rank(W_T)=\rank(U_T)$.
\end{enumerate}
\end{observation}
\begin{proof}
For the first property, write $f(x)=g\trans x+b$. The vector
$(f(p_i))_{i\in S}$ is the product of the vector $(g\trans,b)$ with the matrix 
$U_S$, so it belongs to the row space of $U_S$. Since the rows
of $W$ form a basis of this row space, there exists
$h\in\R^r$ such that $(f(p_i))_{i\in S}=h\trans W$.

For the second property, every row of $W_T$ is a row of $U_T$,
so the row space of $W_T$ is contained in that of $U_T$.
Conversely, every row of $U_T$ is the restriction to $T$ of a
row of $U_S$, and each row of $U_S$ is a linear combination of
the rows of $W$. Restricting this combination to $T$ shows that
the row space of $U_T$ is contained in that of $W_T$. Thus the
row spaces, and hence the ranks, are equal.
\end{proof}

\paragraph*{An algorithmic result.}
A matrix $W\in\R^{r\times m}$ has full row rank if its $r$ rows
are linearly independent. Let $W$ be such a matrix with columns
$w_1,\ldots,w_m$, and let $z=(z_1,\ldots,z_m)\trans\in\R^m$
be a positive vector. Define
$$
B_z=W\diag(z)W\trans=\sum_{i=1}^m z_iw_iw_i\trans.
$$
For any nonzero $h\in\R^r$, the full row rank of $W$
implies $W\trans h\neq 0$ (Here, $0$ denotes the zero vector in $\mathbb{R}^m$). Hence, at least one
$h\trans w_i$ is nonzero, and, since every $z_i>0$, $
h\trans B_z h =\sum_{i=1}^m z_i(h\trans w_i)(w_i \trans h)
=\sum_{i=1}^m z_i(h\trans w_i)^2>0.$ 
Thus, $B_z$ is positive definite and hence invertible.
We can therefore define
$$
\tau_i(z)=z_iw_i\trans B_z^{-1}w_i,
\qquad
\tau(z)=(\tau_1(z),\ldots,\tau_m(z))\trans.
$$

The following two results are due to Dadush and
Ramachandran~\cite{DR24}.

\begin{proposition}[{\cite{DR24}}]\label{prop:tau}
Let $W\in\R^{r\times m}$ have full row rank and let
$z\in\R^m$ be a positive vector. With $B_z$ and
$\tau_i(z)$ as defined above, for every $i\in[m]$ we have
$0\leq\tau_i(z)\leq 1$, and
$\sum_{i=1}^m\tau_i(z)=r$.
\end{proposition}

\begin{theorem}[{\cite[Theorem~2.1 and Corollary~4.1]{DR24}}]\label{thm:scaling}
Let $W\in\R^{r\times m}$ have full row rank, let
$c=(c_1,\ldots,c_m)\trans\in\R^m$ satisfy $0<c_i\leq 1$ for every
$i\in[m]$ and $\sum_{i=1}^m c_i=r$, and let $0<\varepsilon<1$.
In the real-RAM model, a deterministic
algorithm returns either a positive vector
$z\in\R^m$ with $\norm{\tau(z)-c}\leq\varepsilon$, or a
subset $T\subseteq[m]$ with
$$\sum_{i\in T}c_i>\rank(W_T).$$
It uses $O(m^3\log(m/\varepsilon))$ iterations. Each iteration
uses $O(m\log m)$ comparisons, $O(mr^2\log m)$ matrix
operations (multiplication, inversion, and determinant computation)
on $r\times r$ matrices, and $O(m)$
Gram--Schmidt computations on $r\times m$ matrices.
If $W$, $c$, and $\varepsilon$ are rational, there is a deterministic
implementation that returns such a positive rational vector $z$
or such a subset in time polynomial in the input encoding length
and $\log(1/\varepsilon)$.
\end{theorem}

For real input, we use their algorithm without the step that controls
the binary encoding length of $z$. By Propositions~2.1 and~2.2,
Lemma~2.1, and Theorem~2.2 of~\cite{DR24}, each remaining update
decreases the squared error by at least a $1/(5m^3)$ fraction
of its current value, giving the same asymptotic iteration bound.
These steps require no rounding oracle (see Section~6 of~\cite{DR24}).
For rational input, we use their full algorithm.

We denote the algorithm of Dadush and Ramachandran
stated in Theorem~\ref{thm:scaling} by
$\textsc{DRAlgo}(W,c,\varepsilon)$ and write its
output as a pair $(T,z)$. It returns one of the following two forms:
\begin{itemize}
\item $(\varnothing,z)$, where $z$ is a positive vector and
$\norm{\tau(z)-c}\leq\varepsilon$;
\item $(T,\varnothing)$, where $T\neq\varnothing$ and
$\sum_{i\in T}c_i>\rank(W_T)$.
\end{itemize}
Here $\varnothing$ in the first component indicates that
no subset is returned, while $\varnothing$ in the second
component indicates that no vector is returned. When the columns
of $W$ are indexed by a set $S$, we use the same indices for
the entries of $c$ and $z$, and for the returned subset
$T\subseteq S$.

\section{Proof of Theorem~\ref{thm:main}}\label{sec:mainproof}

We first give a condition under which a weighted mean of
a subset of the input points has large depth.

\begin{lemma}\label{lem:depth}
Let $S\subseteq[n]$ be nonempty, let $m=|S|$, and let
$W\in\R^{r\times m}$ be a row basis of $U_S$, where
$r=\rank(U_S)$. For positive real numbers $(a_i)_{i\in S}$,
define\footnote{The matrix $M_a$ is positive definite, since $M_a$ is nothing but $B_{a^2}$ which is positive definite. Hence,
$M_a$ is invertible.}
$$
M_a=\sum_{i\in S}a_i^2w_iw_i\trans,
\qquad
\ell_i=a_i^2w_i\trans M_a^{-1}w_i,
\qquad
q=\frac{\sum_{i\in S}a_ip_i}{\sum_{i\in S}a_i}.
$$
If, for some $\beta>0$, we have $\ell_i\leq\beta$
for every $i\in S$, then
$\depth_{P_S}(q)\geq\lceil 1/(2\beta)\rceil$.
\end{lemma}
\begin{proof}
Consider a halfspace containing $q$. Let $f$ be a nonconstant affine function with $f(q)=0$ representing such a halfspace.
First suppose that $f(p_i)=0$ for every $i\in S$. Both
closed halfspaces bounded by $\{x:f(x)=0\}$ then contain all
$m$ points of $P_S$. Set $z_i=a_i^2$ for every $i\in S$. Since
$\ell_i=\tau_i(z)$, Proposition~\ref{prop:tau}, applied
to the columns indexed by $S$, gives
$\sum_{i\in S}\ell_i=r\geq 1$. Since $\ell_i\leq\beta$ for every $i\in S$ and
$\sum_{i\in S}\ell_i=r\geq 1$, we have
$1\leq r=\sum_{i\in S}\ell_i\leq m\beta$.
Thus $\beta\geq 1/m$.
Consequently, $m\geq\lceil 1/(2\beta)\rceil$.

Now suppose that $f(p_i)\neq 0$ for at least one $i\in S$.
By Observation~\ref{obs:rowbasis}(i), choose
$h\in\R^r$ with $f(p_i)=h\trans w_i$ for all $i\in S$,
and set $x_i=a_if(p_i)=a_i h\trans w_i$.  Since
$q=\sum_{i\in S}a_ip_i/\sum_{i\in S}a_i$ and $f(q)=0$,
we have,

$$\sum_{i\in S}x_i= \sum_{i\in S}a_if(p_i) = \sum_{i \in S} a_i \times \sum_{i\in S}a_if(p_i) / \sum_{i \in S} a_i = \sum_{i \in S} a_i \times f(q) = 0.$$

Put
$E=\sum_{i\in S}x_i^2 = \sum_{i\in S}(a_if(p_i))^2 = \sum_{i\in S} a_i^2(h\trans w_i)^2 = h\trans M_a h>0$. Since $M_a$ is positive definite, it has a unique symmetric
positive definite square root, denoted by $M_a^{1/2}$,
satisfying $(M_a^{1/2})^2=M_a$. We denote its inverse by
$M_a^{-1/2}$. Let $y=M_a^{1/2}h$ and $v=M_a^{-1/2}w_i$.
By the  Cauchy--Schwarz, we have, \begin{center}
$\displaystyle
\begin{gathered}
(y \trans v)^2 \leq (y \trans y)(v \trans v) \\
\Rightarrow (h \trans w_i)^2 \leq (h \trans M_a h)
(w_i \trans M_a^{-1} w_i) \\
\Rightarrow a_i^2 (h \trans w_i)^2 \leq (h \trans M_a h)
(a_i^2 w_i \trans M_a^{-1} w_i) \\
\Rightarrow x_i^2 \leq E \ell_i \\
\Rightarrow x_i^2 \leq \beta E.
\end{gathered}
$
\end{center}

Let $M=\max_{i\in S}|x_i|$ and let
$k_+=|\{i\in S:x_i>0\}|$. Since $\sum_{i \in S} x_i = 0$, the positive $x_i$ sum to half the sum of all $|x_i|$. Therefore,
$$
E\leq M\sum_{i\in S}|x_i|
=2M\sum_{\substack{i\in S\\x_i>0}}x_i
\leq 2k_+M^2
\leq 2k_+\beta E.
$$
Here $x_i^2\leq M|x_i|$ and $M^2\leq\beta E$, while each
of the $k_+$ positive terms is at most $M$.
Canceling $E>0$ gives $k_+\geq 1/(2\beta)$. Applying
the same argument to $-f$ gives this bound for the number
of negative terms as well. Since $a_i>0$, $x_i$ and $f(p_i)$ have the same sign. Each closed
halfspace bounded by $\{x:f(x)=0\}$ thus contains at least
$\lceil 1/(2\beta)\rceil$ retained points. The reduction
to halfspaces with boundary through $q$ proves the lemma.
\end{proof}

\subsection{Algorithm}\label{subsec:main_algo}

We now present the algorithm for computing a point satisfying
the depth guarantee in Theorem~\ref{thm:main}.

\noindent\textbf{Input:} A nonempty indexed multiset
$P=(p_1,\ldots,p_n)$ of points in $\R^d$.

\noindent\textbf{Output:} A point $q$ satisfying
Equation~\eqref{eq:main}.

\begin{enumerate}
\item\label{step:initialize}
Set $\theta=1/(4n)$, $S_1=[n]$, and $t=1$.

\item\label{step:rank}
Let $m_t=|S_t|$, form the matrix $U_{S_t}$,
and compute $r_t=\rank(U_{S_t})$.

\item\label{step:rankone}
If $r_t=1$, return
any point of $P_{S_t}$ and stop, since all points of $P_{S_t}$
coincide in this case. Otherwise, select a row basis $W_t$ of
$U_{S_t}$.

\item\label{step:call}
Let $c^{(t)}\in\R^{m_t}$ be a vector whose entries are indexed
by $S_t$, i.e., $c_i^{(t)}$ is an entry of $c^{(t)}$ for each
$i\in S_t$,
and set
$$
c_i^{(t)}=\frac{r_t}{m_t}\quad\text{for every }i\in S_t,
\qquad
\varepsilon_t=\theta\frac{r_t}{m_t}=\frac{r_t}{4nm_t}.
$$
Compute
$(T_t,z)=\textsc{DRAlgo}(W_t,c^{(t)},\varepsilon_t)$
using the implementation for real input in
Theorem~\ref{thm:scaling}.

\item\label{step:restrict}
If $T_t\neq\varnothing$, set $S_{t+1}=T_t$, replace $t$
by $t+1$, and return to Step~\ref{step:rank}.

\item\label{step:mean}
Otherwise, $T_t=\varnothing$ and $z$ is a positive vector
whose entries are indexed by $S_t$. Set $a_i=\sqrt{z_i}$
for every $i\in S_t$, return
$$
q=\frac{\sum_{i\in S_t}a_ip_i}{\sum_{i\in S_t}a_i},
$$
and stop.
\end{enumerate}

We now prove the correctness of the algorithm.

\begin{proof}[Proof of Theorem~\ref{thm:main}]
Since $S_1=[n]$, we have $P_{S_1}=P$. Thus, the initial
rank is $r_1=\rank(U_{S_1})=1+\dim\aff(P)=s+1$. We first analyze an iteration
in which $\textsc{DRAlgo}$ returns a nonempty subset.

\begin{claim}\label{claim:progress}
If $\textsc{DRAlgo}$ returns $(T_t,\varnothing)$ in iteration $t$, then
$1\leq r_{t+1}<r_t$ and $m_{t+1}/r_{t+1}>m_t/r_t$.
\end{claim}
\begin{claimproof}
By Theorem~\ref{thm:scaling}, $\sum_{i\in T_t}c_i>\rank((W_t)_{T_t})$, and by
Observation~\ref{obs:rowbasis}(ii) we have
$\rank((W_t)_{T_t})=\rank(U_{T_t})=r_{t+1}$. Since $|T_t|=m_{t+1}$ and $c_i=r_t/m_t$ for every $i \in T_t$, we have
$ m_{t+1}r_t/m_t= \sum_{i\in T_t}c_i > \rank((W_t)_{T_t}) = r_{t+1}$. The subset $T_t$ is nonempty,
since otherwise both sides of the inequality $m_{t+1}r_t/m_t>r_{t+1}$ would be zero. Its columns are nonzero, so
$r_{t+1}\geq 1$. Since $m_{t+1}\leq m_t$, the same strict inequality implies
$r_{t+1}<r_t$. Also, since $m_{t+1}r_t/m_t>r_{t+1}$ and $r_{t+1}\geq 1$, we have 
$m_{t+1}/r_{t+1}>m_t/r_t$.
\end{claimproof}

\medskip

By Claim~\ref{claim:progress}, whenever $T_t\neq\varnothing$,
the rank $r_t$ decreases by at least one. Since $r_t\geq 1$, the
algorithm can update $S_t$ at most $r_1-1$ times. If the
algorithm does not stop earlier, then after $r_1-1$ updates,
we have $r_t=1$, and the algorithm stops in
Step~\ref{step:rankone}. Hence, the algorithm performs at most
$r_1$ iterations. The same claim shows that
$m_{t+1}/r_{t+1}>m_t/r_t$ whenever $T_t\neq\varnothing$.
Since $m_1=n$, we have
$m_t/r_t\geq m_1/r_1=n/r_1$ throughout the algorithm.

If the algorithm stops with $r_t=1$, then
$\dim\aff(P_{S_t})=r_t-1=0$, so all points in $P_{S_t}$ coincide.
Let $q$ be their common point. Every closed halfspace containing
$q$ contains all $m_t$ points in $P_{S_t}$, counted with their
multiplicities. Since $P_{S_t}$ is a submultiset of $P$ and $r_t=1$, we obtain
$\depth_P(q)\geq m_t=m_t/r_t\geq n/r_1$.
Since $\depth_P(q)$ is an integer, we have 
$\depth_P(q)\geq\lceil n/r_1\rceil
\geq\lceil n/(2(s+1))\rceil \geq\lceil n/(2(d+1))\rceil $. This proves
Equation~\eqref{eq:main}.

Suppose instead that $\textsc{DRAlgo}$ returns $(\varnothing,z)$
in iteration $t$.
Theorem~\ref{thm:scaling} implies, for every $i\in S_t$,
$\tau_i(z)\leq r_t/m_t+\varepsilon_t
=(1+\theta)r_t/m_t$. Since $a_i^2=z_i$, the quantities
in Lemma~\ref{lem:depth} satisfy
$\ell_i=\tau_i(z)\leq(1+1/n)r_t/m_t$.
Lemma~\ref{lem:depth} and $m_t/r_t\geq n/r_1$ give
\begin{equation}\label{eq:depthbound}
\hfill
\depth_P(q)\geq\depth_{P_{S_t}}(q)
\geq\frac{m_t}{2(1+1/n)r_t}
\geq\frac{n^2}{2r_1(n+1)}
>\frac{n-1}{2r_1}.
\hfill
\end{equation}
The strict inequality follows from
$n^2/(n+1)=n-1+1/(n+1)$. Since $\depth_P(q)$ is an integer,
$$
\depth_P(q)\geq
\left\lfloor\frac{n-1}{2r_1}\right\rfloor+1
=\left\lceil\frac{n}{2r_1}\right\rceil.
$$
The identity holds because $n$ and $2r_1$ are positive
integers. As $r_1=s+1\leq d+1$, this proves
Equation~\eqref{eq:main}. All weights are positive, so
$q\in\conv(P_{S_t})\subseteq\conv(P)$.

It remains to analyze the running time of the algorithm.
Let $N=n+d$. Steps~\ref{step:initialize}, \ref{step:rank},
and~\ref{step:rankone} take $O(N^3)$ time using Gaussian
elimination. Since $m_t\leq n$, $r_t\leq d+1$, and
$\varepsilon_t=r_t/(4nm_t)$, by Theorem~\ref{thm:scaling},
$\textsc{DRAlgo}$ performs $O(N^4)$ iterations. Each
iteration requires at most $O(N^4)$ matrix operations and
Gram--Schmidt computations, each taking at most $O(N^3)$
time. Thus, Step~\ref{step:call} takes $O(N^{11})$ time.
Steps~\ref{step:restrict} and~\ref{step:mean} take $O(n)$
and $O(nd)$ time, respectively. Since our algorithm performs
at most $s+1\leq N$ iterations, the total running time is
$O((n+d)^{12})$, which is polynomial in both $n$ and $d$.
\end{proof}

A tighter bound on the running time can be obtained by a
more detailed analysis. However, our main objective in this
paper is to establish that the problem can be solved in
time polynomial in both $n$ and $d$.

\section{Proof of Theorem~\ref{thm:main2}}\label{sec:rationalproof}
For rational input, the exact square roots used above may
be irrational. We instead approximate the weights from
above and form the weighted mean exactly from the resulting
rational numbers. The next lemma shows that the resulting
quantities $\ell_i$ still satisfy the required upper bound.

\begin{lemma}\label{lem:rounding}
Let $W\in\Q^{r\times m}$ have full row rank, and let
$z=(z_1,\ldots,z_m)\trans$ be a positive rational vector.
Suppose that $0<\theta\leq 1/4$ is rational and that
$\tau_i(z)\leq(1+\theta)r/m$ for all $i\in[m]$.
Positive rational weights $a_1,\ldots,a_m$ satisfying
$$\sqrt{z_i}\leq a_i\leq(1+\theta)\sqrt{z_i}
\quad\text{for every }i\in[m]$$
can be computed in time polynomial in the total binary
encoding length of $z$ and $\theta$.
For $M_a=\sum_{i=1}^m a_i^2w_iw_i\trans$, these weights
satisfy
$$
a_i^2w_i\trans M_a^{-1}w_i
\leq(1+4\theta)\frac rm
\quad\text{for every }i\in[m].
$$
Their total binary encoding length is polynomial in the
same input length.
\end{lemma}
\begin{proof}
First suppose we have positive rational weights $a_i$ with $\sqrt{z_i}\leq a_i\leq(1+\theta)\sqrt{z_i}$
for every $i\in[m]$. Since $a_i^2\geq z_i$ for
every $i\in[m]$, we have $B_z\preceq M_a$ and hence
$M_a^{-1}\preceq B_z^{-1}$, since inversion reverses the
order of positive definite matrices. It follows that
$$
a_i^2w_i\trans M_a^{-1}w_i
\leq(1+\theta)^2z_iw_i\trans B_z^{-1}w_i
\leq(1+\theta)^3\frac rm
\leq(1+4\theta)\frac rm.
$$
The last inequality holds because
$(1+\theta)^3=1+3\theta+3\theta^2+\theta^3$
and $3+3\theta+\theta^2<4$ for $0<\theta\leq 1/4$.

To construct $a_i$, find an integer $e$ for which
$1\leq z_i/2^{2e}<4$. The bit lengths of the numerator
and denominator give a candidate exponent; exact
comparisons determine the required $e$.
The square root of $z_i/2^{2e}$ lies in $[1,2)$.
Bisect this interval, comparing the square of each
rational midpoint with $z_i/2^{2e}$.
After $O(1+\log(1/\theta))$ bisections, its width is
at most $\theta$. The upper endpoint is at most
$1+\theta$ times the true square root, since that
square root is at least one. Multiplying the upper
endpoint by $2^e$ gives the required $a_i$.
The exponent has magnitude bounded by the encoding
length of $z_i$, and the bisection endpoints have
$O(1+\log(1/\theta))$ fractional bits. Thus the
construction and the resulting encodings have the
stated polynomial bounds.
\end{proof}

\paragraph*{Algorithm.}
For a nonempty indexed multiset $P$ of points in $\Q^d$,
we use the algorithm described in
Subsection~\ref{subsec:main_algo} with the following two changes:
\begin{enumerate}
\item In Step~\ref{step:call}, use the implementation for rational
input in Theorem~\ref{thm:scaling}. Thus, if
$T_t=\varnothing$, the returned vector $z$ is positive and rational.
\item In Step~\ref{step:mean}, use Lemma~\ref{lem:rounding} to
compute positive rational weights satisfying
$\sqrt{z_i}\leq a_i\leq(1+\theta)\sqrt{z_i}$ for every
$i\in S_t$. Return the weighted mean in that step using
exact rational arithmetic.
\end{enumerate}
We now prove that these changes give the guarantee of
Theorem~\ref{thm:main2} in polynomial bit complexity.

\begin{proof}[Proof of Theorem~\ref{thm:main2}]
Let $r_1=s+1$. Claim~\ref{claim:progress} applies to every
restriction to a returned nonempty subset, so the algorithm makes at most $r_1$
iterations and preserves $m_t/r_t\geq n/r_1$.
If $\textsc{DRAlgo}$ returns $(\varnothing,z)$ in iteration $t$,
then $z$ is positive and rational, and
$\tau_i(z)\leq(1+\theta)r_t/m_t$ for every $i\in S_t$.
From Lemma~\ref{lem:rounding}, we have rational weights $a_i$ that satisfy
$\ell_i\leq(1+4\theta)r_t/m_t=(1+1/n)r_t/m_t$. The point $q$ is the weighted mean with $a_i$ as the rational weights. 
Lemma~\ref{lem:depth} therefore gives exactly the lower
bound in Equation~\eqref{eq:depthbound} for rational point $q$. The same integer argument
proves Equation~\eqref{eq:main2}. If the algorithm stops
at rank one, the returned input point has depth at
least $m_t\geq n/r_1$, as before.

We finish by calculating the binary encoding lengths.
Each row basis is selected directly from the original
homogeneous matrix restricted to the current indices.
Thus every matrix supplied to the algorithm in
Theorem~\ref{thm:scaling} consists of original rational
coordinates and ones, with encoding length polynomial
in $L$. Rank computations and row selection use exact
rational linear algebra with polynomial bit complexity.
The parameters $r_t/m_t$ and $r_t/(4nm_t)$ have
$O(\log(n+1))$ bits. By
Theorem~\ref{thm:scaling}, each call has polynomial
bit complexity in $L$ and returns a positive rational vector $z$
of polynomial encoding length or a subset of indices.

Lemma~\ref{lem:rounding} uses $O(\log(n+1))$ bisections
per weight and returns rational weights of polynomial
encoding length. Each coordinate of the weighted mean
is a quotient of sums of at most $n$ rational terms.
A common denominator can be formed as a product of
the denominators of these terms; its bit length is
bounded by the sum of their bit lengths. The
corresponding numerators, their sums, and the final
quotient therefore also have polynomial bit length.
Consequently, the exact mean $q\in\Q^d$ is computable
in polynomial time in $L$. There are at most
$r_1\leq\min\{n,d+1\}$ iterations, so the entire
algorithm has polynomial bit complexity.
\end{proof}

\section{Conclusion}\label{sec:conclusion}
We gave deterministic algorithms that compute a point
of depth at least $\lceil n/(2(s+1))\rceil$, where $s$
is the affine dimension of the input multiset.
Our first result works for arbitrary real coordinates
in polynomial time in $n$ and $d$ in the real-RAM model.
Our second result shows that,
for rational input points, a rational point with the
same depth guarantee can be computed in deterministic
polynomial time in the total binary encoding length of
the input.

Both results use the algorithm of Dadush and Ramachandran
on homogeneous coordinates. We restrict to subsets when
a rank inequality is violated and use the returned positive
vector to compute weights whose weighted mean satisfies
the required depth bound.

The factor two in our depth guarantee comes from the bound
$\lceil 1/(2\beta)\rceil$ in Lemma~\ref{lem:depth}.
Reducing the coefficient of $\beta$ in the denominator
and, in particular, attaining the full centerpoint guarantee
may require new techniques. 

\paragraph*{Statement on AI usage} AI was not used to obtain any of the technical results in this article. It was used only for checking typographical and grammatical errors and for sentence modifications.

\bibliography{references}
\end{document}